\documentclass[11pt]{article}
\usepackage{fullpage}
\usepackage[T1]{fontenc}
\usepackage{amsmath, amsthm}   
\usepackage{newtxtext}
\usepackage[varvw]{newtxmath}  
\usepackage{graphicx}
\usepackage{algorithm}
\usepackage{algpseudocode}

\newcommand{\diag}{\textrm{diag}}
\newcommand{\h}{\ensuremath{H^{\dagger/2}}}

\newtheorem{theorem}{Theorem}[section]
\newtheorem{lemma}[theorem]{Lemma}

\newcommand{\Tr}{\operatorname{Tr}}

\begin{document}
\title{Edge Augmentation to Improve Algebraic Connectivity}
%
%

\author{Prasanth Yalamanchili\thanks{Kahlert School of Computing, University of Utah, \texttt{prasanthco100@gmail.com}} \and Aditya Bhaskara\thanks{Kahlert School of Computing, University of Utah, \texttt{a.bhaskara@utah.edu}}}
\date{}

%
%
%
\maketitle              
\begin{abstract}
We consider the following problem: given a graph $G= (V, E)$ and a budget $k$, add at most $k$ new edges to the graph in order to maximize the second smallest eigenvalue of the Laplacian of the resulting graph. This problem, termed algebraic connectivity augmentation, has been studied in the context of multiple applications; heuristics involving SDP rounding and entries of the Fiedler vector have been proposed. However, the best known approximation guarantees (that do not make additional assumptions) involve an $\textsc{opt}$ versus $\textsc{opt}^2$ type gap, even for bi-criteria approximation. We give new, constant factor approximation guarantees. Our algorithms are based on a novel SDP relaxation, that is inspired by a general rounding lemma that we introduce, which may be of independent interest.  
\end{abstract}
\section{Introduction}\label{sec:intro}

Well-connectedness is a fundamental requirement on graphs arising in various domains. From power grids, to peer-to-peer communication networks, to distributed computation, a well-connected graph provides a reliable backbone for propagation or communication. The \emph{Fiedler value} of a graph, a notion that goes back to the early work of~\cite{fiedler1973algebraic}, is a fundamental algebraic metric for measuring the connectivity of graphs. Defined as the second smallest eigenvalue of the Laplacian matrix associated with a graph (i.e., $\lambda_2 (L)$), the Fiedler value and the associated eigenvector (known as the Fiedler vector) have played a foundational role in graph partitioning and segmentation~\cite{pothen1990partitioning,shi2000normalized,spielman2007spectral}. $\lambda_2 (L)$ also determines properties of random walks on a graph, such as the mixing time~\cite{levin2017markov}.

Given its role as a significant \emph{algebraic} metric of connectivity, a classic problem in the field of network design is to construct graphs for which $\lambda_2$ is large. Construction of such \emph{algebraic expanders} has been a key research area, that has led to several beautiful results at the intersection of graph theory and spectral analysis~\cite{lubotzky1988ramanujan,marcus2015interlacing}. A problem that has received comparatively lesser attention is the \emph{augmentation} version: given a graph $G$ and a budget $k$, add $k$ new edges to $G$ to maximize $\lambda_2$ of the Laplacian of the resulting graph.\footnote{Throughout the paper, we will work with the \emph{unnormalized} Laplacian of the graph.} This problem was initially studied by Ghosh and Boyd~\cite{ghosh2006growing}. They introduced a natural semidefinite programming (SDP) relaxation for the problem (\eqref{eq:standard-sdp} below), and provided heuristics for rounding this SDP. 

This edge augmentation problem has also been studied in several applied domains. E.g., in statistical ranking from pairwise comparisons, the items form the vertices of a graph and the observed comparisons its edges. The robustness of the inferred ranking is governed by the algebraic connectivity of this comparison graph, so deciding which $k$ additional comparisons to collect is precisely the algebraic connectivity augmentation problem~\cite{osting2013enhanced,osting2014optimal}. In consensus-based coordination of multi-agent systems, the rate at which the agents reach agreement is controlled by $\lambda_2$ of the communication graph~\cite{olfati2004consensus,olfati2007consensus,bamieh2012coherence}. More
generally, $\lambda_2$ is one of several spectral measures of the performance and robustness of large-scale networks~\cite{bamieh2012coherence,siami2014systemic}, and in these applications, adding links to improve such measures has been studied in~\cite{siami2017growing,siami2014systemic}. Similarly, in distributed optimization, the convergence rate of methods like dual averaging depends on the spectral gap of the underlying network~\cite{duchi2012dual}; thus increasing $\lambda_2$ speeds up convergence rates. 

In most of the applications above, the existing research develops heuristic algorithms, ranging from rounding heuristics for the natural SDP, to edge addition using the Fiedler vector (e.g., repeatedly connecting vertices whose Fiedler values are furthest apart). Unfortunately, these methods do not come with approximation guarantees on the quality of the solution produced. On the hardness side, Mosk-Aoyama~\cite{mosk2008maximum} showed that maximizing $\lambda_2$ by adding $k$ edges is NP-hard (though they do not show any hardness of approximation). The work of Kolla et al.~\cite{kolla2010subgraph} was the first to prove non-trivial approximation guarantees. They studied algebraic connectivity augmentation in the context of subgraph  sparsification, and subsequent works~\cite{manghiuc2020augmenting,lamperski2025simple}
obtained faster algorithms and simpler rounding schemes for variants of the problem. However, these results turn out to have considerable weaknesses: in some of them, the augmentation allows for weighted edges; moreover, to the best of our knowledge, none of the works achieves a multiplicative factor approximation guarantee. Specifically, both~\cite{kolla2010subgraph} and~\cite{manghiuc2020augmenting} only guarantee that if the optimum objective value is $\lambda^*$, then the algorithm achieves an objective value roughly $(\lambda^*)^2 / \Delta$, where $\Delta$ is a degree parameter. This holds even when the algorithm is allowed to add a constant factor more edges than the target $k$. Our goal is to obtain much better guarantees, without making additional assumptions as in~\cite{lamperski2025simple}. 

The problem is also closely related to \emph{experimental design}, where the goal is to select $k$ vectors $v_i$ from a given collection so as to optimize a spectral function of $\sum_i v_i v_i^\top$; maximizing the smallest eigenvalue corresponds to so-called ``E-optimal'' design (see the works of~\cite{allenzhu2021near,lau2022local,lau2022spectral,lau2025experimental}). In the \emph{augmented} variant, one starts with an existing matrix $A$ and the goal is to maximize the smallest eigenvalue of $A + \sum_i v_i v_i^\top$ (where the sum is over the selected vectors). Note that connectivity augmentation is the special case in which $A$ is a graph Laplacian and the candidate vectors $v_i$ correspond to the set of all edges absent in the given graph.

As it turns out, the difficult regime for edge augmentation (and also augmented experimental design) is that of $k \ll n$. When $k \ge n$, the known results of~\cite{lau2025experimental}, building on the method of interlacing polynomials introduced by~\cite{marcus2022interlacing3}, can be used to obtain constant factor bi-criteria approximations. Intuitively, when $k\ge n$, we have sufficient edge budget to cover ``all directions''. But when $k \ll n$, we want to cover only the small eigenvalue directions, but since the eigenvectors are spread out, it is not clear how to do this with only $k$ edges. The integrality gap that we present for the standard SDP formalizes this rough intuition.

\paragraph{\bf Statement of AI Use.}  The main result was obtained via interaction with ChatGPT Astra and ChatGPT 6.1-Sol, as we were trying to look for conditions under which rounding as in Lemma~\ref{lem:rounding} is possible. The authors have simplified and cleaned up the presentation; we take full responsibility for the current writing and content. While the argument in Lemma~\ref{lem:rounding} can be traced to~\cite{marcus2022interlacing3}, the other technical piece of using parallel sums of matrices to show the trace bound, seems novel.

\subsection{Our Results and Overview of Techniques}\label{sec:intro-results}

We will now formally state the main results. Suppose $G = (V, E)$ is an unweighted undirected graph, and let $k$ be a budget parameter. The \emph{algebraic connectivity augmentation problem} is formally defined as the task of finding a set $F$ of edges  $F \subseteq \binom{V}{2}\setminus E$ so as to
\begin{equation}\label{eq:discrete_obj}
 \text{maximize } \lambda_2(L_G + L_F) \text{ subject to } |F|\le k, 
\end{equation}
where $L_G$ is the graph Laplacian $\sum_{e\in E} b_e b_e^\top$, and $L_F := \sum_{e \in F} b_e b_e^\top$ (see Section~\ref{sec:preliminaries} for formal definitions).  We denote by $F^*$ the optimal augmentation, i.e., the solution that optimizes~\eqref{eq:discrete_obj}. We also denote by $t^*$ the optimum objective \emph{value}.  Our main result is the following bi-criteria guarantee:

\begin{theorem}\label{thm:main-augmentation}
Let $G= (V, E)$ be a given graph, and let $t^*$ be the optimal objective value for the algebraic connectivity augmentation problem with a budget of $k\ge 1$. There is an efficient algorithm that outputs a set $F$ of edges in $\binom{V}{2}\setminus E$, such that $|F|\le O(k)$, and
\[ \lambda_2 (L_G + L_F) \ge \frac{t^*}{24}.  \]
\end{theorem}

\paragraph{Remark.} In the main body of the paper, we assume that $k\le n/51$ and derive the guarantees from the Theorem \ref{thm:removing-multiplicities}. When $k$ is larger, it turns out that even the natural semidefinite programming (SDP) relaxation can be rounded to yield the guarantee from Theorem~\ref{thm:main-augmentation}, as discussed in the Introduction above. This case also follows from the prior work of~\cite{lau2020spectral}; for completeness, we present a simple argument in Appendix~\ref{app:large-budget}. 

For $k\le n/51$, we first show that the standard SDP relaxation has an integrality gap of $\Omega\left( \tfrac{n}{k} \right)$, even if we allow an arbitrary constant slack in the edge budget while rounding. We refer to Lemma~\ref{lem:standard-integrality-gap} for the formal statement.  In light of the lemma, it is natural to ask if there are additional constraints that can be placed on the SDP that (a) preserve the optimum objective up to constants, and (b) allow improved rounding. 

The key observation is that this is indeed possible. We show a new rounding lemma, that indeed applies beyond the graph context. Consider any symmetric matrix $A$, and suppose we have a \emph{fractional solution} $W = \sum_i x_i v_i v_i^\top$, where $x_i \ge 0$ and $\sum_i x_i = k$, such that $A + W \succ \theta I$. A natural question is, can we find a ``rounding'', defined as a multiset $F$ such that $|F|\le O(k)$, such that $A + \sum_{i\in F} v_i v_i^\top \succ \theta I$? 

Lemma~\ref{lem:rounding} proves that under an additional trace inequality involving $W$, such a rounding is indeed possible. The proof turns out to be quite short, and similar in spirit to the work of~\cite{marcus2022interlacing3} on interlacing polynomials. We present the proof as a simple, deterministic, iterative procedure. We highlight that this procedure is quite general: it does not use the fact that $v_i$ come from edges in a graph, and further, $A$ is allowed to be an arbitrary symmetric matrix. In this sense, it applies to the \emph{augmented experiment design} problem described above, and can be of independent interest.

The proof of Theorem~\ref{thm:main-augmentation} now proceeds by formulating a new SDP that incorporates the trace inequality from Lemma~\ref{lem:rounding} as a new constraint (to be precise, it imposes a slightly different constraint which suffices to apply the rounding lemma). The challenge is then to prove that this new SDP has a feasible solution whose objective value is not much smaller than $t^*$. This turns out to be the next technical step of the argument. We show this by considering a ``parallel sum'' (defined in Section~\ref{sec:preliminaries} below) between a diagonal matrix corresponding to the optimum augmentation and a regularized version of the original Laplacian. This proves that there is a feasible solution for the new SDP with an objective value at least $\tfrac{t^*}{3}$.

Thus, we can apply our rounding lemma to obtain a multiset $F$ of edges that yields a bi-criteria approximation guarantee for algebraic connectivity augmentation.  As the final step, we show how to move from a solution that is a multiset to one that only selects at most $k$ edges from $\binom{V}{2}\setminus E$. While this step is easier conceptually, it crucially uses the fact that $n\ge 51k$, thus effectively, we can ``route'' repeated edges along short alternate paths, without much loss in the approximation factors.

\section{Preliminaries}
\label{sec:preliminaries}

Let $G=(V,E)$ be a simple unweighted graph on $n=|V|$ vertices. For each possible edge $e=\{u,v\}$, fix an orientation and define
$b_e=\mathbf{e}_u-\mathbf{e}_v$, where $\mathbf{e}_u$ is the standard basis vector indexed by $u$ in $\mathbb{R}^n$. The Laplacian of $G$ is
\[
L_G=\sum_{e\in E}b_e b_e^\top.
\]

The Laplacian is positive semidefinite, and its smallest eigenvalue is zero, with the all-ones vector $\mathbf{1}$ as an eigenvector~\cite{spielman2007spectral}. The algebraic connectivity of $G$ is its second-smallest eigenvalue, $\lambda_2(L_G)$, with an associated eigenvector that is orthogonal to $\mathbf{1}$. This quantity is important in understanding the properties of a network, as we discussed earlier. Finally, in the algebraic connectivity augmentation problem, the goal is to maximize the algebraic connectivity of $G$ by adding at most $k$ new edges. As defined above, we wish to select $F \subseteq \mathcal{E}_{\mathrm{cand}} :=\binom{V}{2}\setminus E$ such that $|F| \le k$ and $\lambda_2 (L_G + L_F)$ is maximized.

\subsection{Parallel sum of matrices}
\label{sec:parallel-sums}
The notion of ``parallel sums'' turns out to be crucial for proving the feasibility of our modified SDP. Following Anderson and Duffin \cite{anderson1969series}, we define the
\emph{parallel sum} $A:B$ of two $d\times d$ positive semidefinite matrices
$A$ and $B$ by
\begin{equation}\label{eq:parallel-sum}
  A:B = A(A+B)^{\dagger}B = A-A(A+B)^{\dagger}A = B-B(A+B)^{\dagger}B.
\end{equation}
Here, $\dagger$ denotes the Moore--Penrose pseudoinverse. When $A$ and $B$
are positive definite, the parallel sum reduces to
$A:B=(A^{-1}+B^{-1})^{-1}$. This formula is analogous to the effective
resistance of two resistors with resistances $R_1$ and $R_2$ connected in
parallel \cite{anderson1969series}:
\[
R_{\mathrm{eff}} = \left(\frac{1}{R_1}+\frac{1}{R_2}\right)^{-1}.
\]
The identities in \eqref{eq:parallel-sum} also imply two useful upper bounds.
Since $A(A+B)^{\dagger}A$ and $B(A+B)^{\dagger}B$ are positive semidefinite,
we have
\begin{equation}\label{eq:parallel-sum-upper-bound}
    A:B \preceq A, \qquad A:B \preceq B.
\end{equation}
The parallel sum also has a variational characterization. By Lemma 18 of
\cite{anderson1969series}, for every $z\in\operatorname{range}(A+B)$ (equivalently,
$z=Au+Bv$ for some $u,v\in\mathbb{R}^d$),
\begin{equation}\label{eq:parallel-variational}
 z^\top(A:B)z
 =\min_{\substack{x,y\in\mathbb{R}^d \\ x+y=z}}
 \bigl(x^\top Ax+y^\top By\bigr).
\end{equation}

\section{Convex Relaxation and Integrality Gap}
\label{sec:standard-formulation}
The natural convex relaxation of the objective in equation~\eqref{eq:discrete_obj} is the following semidefinite program:
\begin{equation}\label{eq:standard-sdp}
\begin{array}{ll}
  \max & \quad t\\
  \text{subject to} \quad
    & L_G + \displaystyle\sum_{e} w_e b_e b_e^\top \succeq t\Pi, \\
    & \displaystyle\sum_{e} w_e \le k, \\
    & 0 \le w_e \le 1, \quad e\in \binom{V}{2} \setminus E.
\end{array}
\end{equation}
Here, $\Pi = I - \frac{1}{n}\mathbf{1}\mathbf{1}^\top$ is the orthogonal projection onto the subspace perpendicular to $\mathbf{1}$.

We next present an example showing that the convex relaxation in problem~\eqref{eq:standard-sdp} has an integrality gap of $\Omega\!\left(\frac{n}{k}\right)$ relative to the discrete problem~\eqref{eq:discrete_obj}. This gap persists even when the discrete solution is allowed to add $ck$ edges, as stated in the following lemma.

\begin{lemma}[Integrality gap of the standard relaxation]
\label{lem:standard-integrality-gap}
Let $G=P_n$ be the path on $n$ vertices. Let $t_{\mathrm{conv}}^*$ be the optimal value of problem~\eqref{eq:standard-sdp} with edge budget $k$, and let $t_{\mathrm{disc}}^*$ be the optimal value of problem~\eqref{eq:discrete_obj} with edge budget $ck$, where $c$ is an arbitrary constant, and $ck \le n-2$. Then
\[
 t_{\mathrm{conv}}^* \ge \Omega\!\left(\frac{n}{k}\right)t_{\mathrm{disc}}^*
\]
\end{lemma}

\begin{proof}
Proof is deferred to Appendix~\ref{app:integralit-gap}
\end{proof}

\newcommand{\R}{\mathbb{R}}
\newcommand{\Wtil}{\widetilde{W}}

\section{Rounding Lemma}
In this section, we present the key rounding lemma that motivates the new semidefinite programming formulation. As noted earlier, the lemma holds for any set of vectors $\{v_i\}$, not necessarily indicator vectors for edges. Informally, the lemma gives a criterion under which if we have a \emph{fractional} $W$ such that $A +W \succ \theta I$, then we can find an \emph{integral} $\Wtil$ such that $A+\Wtil \succ \theta I$. We note that several steps in the proof are similar to the work of~\cite{marcus2022interlacing3}, who bound the least singular values using expected characteristic polynomials.

\begin{lemma}[Rounding under a Trace Constraint]\label{lem:rounding}
Let $A$ be symmetric matrix in $\R^{d\times d}$, and let $v_1,\ldots,v_N\in\R^d$ be arbitrary vectors. Suppose $k, b$ are positive integers, and 
\[
 W=\sum_i x_iv_iv_i^\top,\qquad x_i\ge0,\qquad \sum_i x_i\le k.
\]
For $\theta\in\R$ and $b\ge 1$, suppose that the matrix $W$ satisfies:
\[
 Z_0=A+W-\theta I\succ0,\qquad \Tr(Z_0^{-1}W)\le b.
\]
For any nonnegative integer $r$, there is a deterministic iterative algorithm
that selects a multiset $F \subseteq [N]$ of at most $r$ indices such that
\begin{equation}\label{eq:rounding-conclusion}
 A+\sum_{i\in F}v_iv_i^\top
 \succ\theta I+\left(\frac{r}{k+b}-1\right)W.
\end{equation}
In particular, setting $r= k+b$, we obtain the conclusion $A + \sum_{i\in F} v_i v_i^\top \succ \theta I$.
\end{lemma}

Note that the lemma is extremely general: we do not need any bounds on the norms of $v_i$; the matrix $W$ may be singular, and $A$ need not be positive semidefinite. The only caveat about the lemma is that it outputs a multiset, and not simply a subset of size $r$. In the application to our graph problem, we will see how this is not a serious restriction.

\begin{proof}
The proof proceeds as follows. Let us set $\delta = \tfrac{1}{k+b}$. For 
\[ Z \succ 0 \text{ ~and~ } \Tr(Z^{-1}W) \le b, \]
we claim that for some $i\in [N]$, the matrix $Z' := Z - \delta W + v_i v_i^\top$ satisfies:
\[ Z' \succ 0, \quad \text{ and } \Tr( (Z')^{-1}W) \le b.  \]
In other words, we can subtract off $\delta W$ and replace it with one of the terms $v_i v_i^T$, while still maintaining positive definiteness and the trace bound. We can then apply this observation $r$ times (starting with $Z = Z_0$) to obtain the conclusion of the Lemma. 

Let us thus prove the claim above. Define 
\begin{equation*}
    Y = Z - \delta W, \qquad M = Z^{-1/2} W Z^{-1/2}.
\end{equation*}
We will let $0\le \mu_1 \le \mu_2 \le \dots \le \mu_d$ denote the eigenvalues of $M$. By assumption, we have $\Tr(M) = \Tr(Z^{-1}W) \le b$ (by the cyclicity of the trace). In other words, $\sum_i \mu_i \le b$. 

First, we argue that for any $i$, $Z'$ defined as above satisfies $Z' \succ 0$. Indeed, we argue that $Y \succ 0$; to see this, note that
\[ Z^{-1/2} Y Z^{-1/2} = I - \delta M \succ 0.\]
The last inequality follows because all the eigenvalues of $M$ are at most $b$, and since $\delta = \tfrac{1}{k+b}$, we have $I-\delta M \succ 0$.  This implies that $Y\succ 0$, as desired.

Next, let us consider some index $i$, and look at $Z'$ defined above. By the Sherman-Morrison formula, we have
\[ (Z')^{-1} = (Y+v_i v_i^\top)^{-1} = Y^{-1} - \frac{Y^{-1}v_i v_i^\top Y^{-1}}{1+v_i^\top Y^{-1} v_i}  \]

We want to prove that there exists an $i$ such that $\Tr((Z')^{-1} W \le b$. I.e., we want
\[ \frac{ \Tr(Y^{-1} v_i v_i^\top Y^{-1}W)}{1+v_i^\top Y^{-1} v_i} \ge \Tr(Y^{-1}W) - b.  \]

Now, since $\sum_i x_i v_i v_i^\top = W$ with $x_i \ge 0$ and $\sum_i x_i = k$, to prove the existence of an $i$ as above, it suffices to prove that:
\[ \frac{ \sum_i x_i \cdot \Tr(Y^{-1} v_i v_i^\top Y^{-1}W)}{\sum_i x_i \cdot \left( 1+v_i^\top Y^{-1} v_i \right)} \ge \Tr(Y^{-1}W) - b \iff  \frac{\Tr (Y^{-1}W Y^{-1}W)}{k + \Tr(Y^{-1}W)} \ge \Tr(Y^{-1}W) - b. \]

Now it turns out that both the expressions above can be expressed cleanly in terms of $\mu_i$ as defined above. Recall that
\[ M = Z^{-1/2} W Z^{-1/2} \implies Y = Z^{1/2} (I - \delta M) Z^{1/2} \implies Y^{-1} = Z^{-1/2} (I - \delta M)^{-1} Z^{-1/2}.  \]
This implies (by the cyclicity of the trace), together with the fact that $M$ and $(I - \delta M)^{-1}$ have the same eigenvectors,
\[ s := \Tr( Y^{-1}W) = \sum_i \frac{\mu_i}{1-\delta \mu_i}; \qquad T := \Tr(Y^{-1}W Y^{-1}W) = \sum_i \frac{\mu_i^2}{(1-\delta \mu_i)^2}.  \]
As noted above, our goal is to prove that $T \ge (s-b) (k+s)$. If $s <b$, the claim is immediate since $T\ge 0$, so let us assume that $s \ge b$; thus the terms on the RHS are non-negative. By Cauchy-Schwarz, we have
\[ s^2 = \left( \sum_i \sqrt{\mu_i} \cdot \frac{ \sqrt{\mu_i}}{1-\delta \mu_i} \right)^2 \le \left( \sum_i \mu_i \right)  \left( \sum_i \frac{\mu_i}{(1-\delta \mu_i)^2} \right).  \]
Now by assumption, the first term on the RHS is $\le b$, and the second term, by definition is exactly equal to $s + \delta T$. Plugging in $\delta = \tfrac{1}{k+b}$, we have:
\[ T \ge \frac{s(s-b)}{b\delta} = (s-b) \cdot \frac{s (k+b)}{b}  \]

Since $s \ge b$, the second term on the RHS can be simplified as $\tfrac{s(k+b)}{b} = \tfrac{s}{b} \cdot k + s \ge k+s$. This shows that $T\ge (s-b)(k+s)$. By the averaging argument above, it proves the existence of an index $i$ as desired.
\end{proof}

\section{Algorithm for Approximate Augmentation}
This section develops an algorithm for algebraic connectivity
augmentation, our main result. We first formulate a new SDP with a extra trace constraint (as in problem \eqref{eq:constrained-sdp}), then use the rounding lemma (as in Lemma \ref{lem:rounding}) to convert a fractional solution into
an edge multiset. Finally, we show how to remove repeated edges and handle
the different budget regimes.

\subsection{Semidefinite relaxation with trace constraint}
We formulate a constrained semidefinite program with an auxiliary matrix
$H$ defined by one of its constraints and then add a trace constraint corresponding to it. This matrix $H$ in turn helps us to connect to matrix $Z_0$ and the trace constraint in the rounding lemma (Lemma \ref{lem:rounding}), which in turn makes the rounding feasible with $O(k)$ edges. 

We then see Lemma~\ref{lem:witness-proving} that
constructs a feasible solution from an optimal discrete augmentation solution using the parallel matrices that are defined in section \ref{sec:parallel-sums} that guarantee a good optimal value in solving this new semidefinite program.

\begin{equation}\label{eq:constrained-sdp}
\begin{aligned}
\text{max}&\text{imize} \quad t \quad \text{ subject to}\\
  & L_G+W \succeq t\Pi,\\
  & W=\sum_{e}w_e b_e b_e^\top,\\
  & \sum_{e}w_e \le k,\\
  & H = L_G+3t\Pi,\\
  & \Tr(H^\dagger W) \le 2k,\\
  &t\ge0, \quad w_e \ge0,\quad e\in \binom{V}{2} \setminus E.
\end{aligned}
\end{equation}

\begin{lemma}[Feasible witness for the constrained SDP] \label{lem:witness-proving}
Let $F^{*}$ be the optimal set of $k$ edges that are augmented to graph $G$ to produce the optimal value $t^{*} = \lambda_2(L_{G}+L_{F^{*}})$ in problem~\eqref{eq:discrete_obj}. Then the constrained program~\eqref{eq:constrained-sdp} has a feasible solution with objective value
at least $t^*/3$.
\end{lemma}

\begin{proof} To prove this lemma, we start by constructing a weighted Laplacian $W^{*}$ and matrix $H^{*}$ using the discrete optimal Laplacian $L_{F^{*}}$ and optimal value $t^{*}$ as follows:
\begin{equation} \label{eq:h_def}
   H^{*} = L_G + t^{*}\Pi
\end{equation}

is a Laplacian matrix formed by the augmenting graph Laplacian matrix $L_G$ with a complete graph Laplacian with weight $(\frac{t^{*}}{n})$ along each edge.

Then, defining $D^{*} = \diag (L_{F^*})$, we construct
\[
W^{*} = H^{*} : D^{*}
\]
that is a parallel sum matrix as defined in Section \ref{sec:parallel-sums}. By analyzing its properties, we show that $W^{*}$ is a Laplacian matrix, i.e., (i) the all-ones vector $\textbf{1}$ lies in the null space of $W^{*}$ and (ii) $ W^ {*} $ is diagonally dominant.

Using the definition of the parallel sum in equation \ref{eq:parallel-sum} for $W^{*}$ together with $H^{*}$ being a Laplacian matrix (i.e., $H^{*} \cdot \textbf{1} = 0$), we can write that
\[
W^{*} \cdot \textbf{1} = D^{*}(D^{*}+H^{*})^{\dagger}H^{*} \cdot \textbf{1} = \textbf{0}.
\]
And then again using the parallel sum definition from equation \ref{eq:parallel-sum}, we can write
\[
    W^{*} = D^{*} - D^{*}(H^{*}+D^{*})^{\dagger}D^{*}.
\]
Here, using the fact that the Laplacian matrix $H^{*}$ is an $M$-matrix and by adding a non-negative diagonal matrix $D^{*}$, $(H^{*}+D^{*})$ is also an $M$-matrix, whose inverse will have all non-negative entries from \cite{plemmons1977m}. This in turn implies that $D^{*}(H^{*}+D^{*})^{\dagger}D^{*}$ contains all non-negative entries, which in turn implies that $W^{*} = D^{*} - D^{*}(H^{*}+D^{*})^{\dagger}D^{*}$ will have all non-diagonal entries as non-positive, with each row summing to the all-ones vector being in the null space. This implies that the diagonal entries are the only non-negative entries in each row, balancing the other non-diagonal entries. Hence, by proving that $W^{*}$ is diagonally dominant, it is a weighted Laplacian matrix. Now, we write it as
\begin{equation} \label{eq:weighted_rep}
 W^{*} = \sum_e w_e ^{*} b_e b_e ^\top
\end{equation}
In addition to $W^{*}$ being Laplacian, it also satisfies the following properties:
\begin{equation} \label{eq: properties}
     \Tr[W^{*}] \le 2k \quad \quad
     \Tr[(H^{*})^{\dagger} W^{*}] \le 2k\quad \quad
     L_G + W^{*} \succeq \frac{t^{*}}{3} \cdot \Pi
\end{equation}
Now, we prove these one after another. Firstly, using the properties of parallel sum matrices as in \eqref{eq:parallel-sum-upper-bound}, we can write that
\[
     W^{*} \preceq D^{*} \quad, \quad   W^{*}\preceq H^{*}
\]
The first inequality $W^{*} \preceq D^{*}$ implies
\[
\Tr[W^{*}] \le \Tr[D^{*}]
\]
Since $\Tr[D^{*}] \le 2k$ from the fact that it as diagonal matrix of $k$-edge Laplacian $L_{F^{*}}$ implies
\begin{equation} \label{eq: weight_bound}
    \Tr[W^{*}] \le 2k \implies \sum_e w_e^{*} \le k
\end{equation}
completing the proof of the first property.

Now, using the second inequality of parallel sum matrices $W^{*} \preceq H^{*}$ implies
\[
\h W^{*} \h\preceq \Pi
\]
where $\Pi$ contains all eigenvalues equal to 1 except the first one being zero.  This in turn implies that all eigenvalues $ \lambda_i(\h W^{*} \h )\le 1$. This, together with the fact that
    \[
     \h W^{*}\h =\h \cdot (D^{*} - D^{*}(H^{*}+D^{*})^{\dagger}D^{*} ) \h= \h \cdot D^{*} \cdot (I - (H^{*}+D^{*})^{\dagger}D^{*})\h
    \]
    says that the rank of matrix $ (H^{*})^{\dagger} W^{*}$ is upper-bounded by rank of matrix $D^{*}$, which we know form that fact the $D^{*}$ is diagonal of at most $k$-edge augmented Laplacian $L_{F^{*}}$, that in-turn implies that there cannot be more than $2k$ vertices that are part of these $k$ edges, which implies that $D^{*}$ will have at most $2k$ non-zero diagonal entries giving
    \[
    \text{Rank}(D^{*}) \le 2k \implies \text{Rank}(\h W^{*}\h) \le 2k
    \]
    Now, using the fact that all eigenvalues $\lambda_i(\h W^{*}\h) \le 1$ and $\text{Rank}(\h W^{*}\h) \le 2k$ implies that there can be only $2k$ non-zero eigenvalues, and each of them is less than 1. which gives
    \[
    \Tr[\h W^{*} \h] = \sum_i \lambda_i(\h W^{*} \h) \le \sum_{i: \lambda_i \neq 0}  \lambda_i(\h W^{*} \h) \le \sum_{i: \lambda_i \neq 0} 1 \le 2k.
    \]
    Now, using the cyclic trace equivalency with $\Tr[\h W^{*} \h] = \Tr[(H^{*})^{\dagger}W^{*}]$ implies
    \begin{equation} \label{eq: rank_bound}
       \Tr[(H^{*})^{\dagger}W^{*}] \le 2k,
    \end{equation}
    completing the proof of the second property. Now to prove the third property, we start by applying another property of parallel sum matrices as in equation \ref{eq:parallel-variational} on $W^{*}$ with $z \in \text{span}(\Pi)$ (i.e., a vector that is perpendicular to the all-ones vector $\textbf{1}$ as below):
    \[
     z^\top W^{*}z
 =\min_{y+x =z}\bigl(x^\top H^{*}x+y^\top D^{*}y\bigr)
 =\min_{y}\bigl((z-y)^\top H^{*}(z-y)+y^\top D^{*}y\bigr).
    \]
    This also implies
    \begin{align*}
     z^\top (L_{G}+ W^{*})z
 &=\min_{y}\bigl( z^T L_G z +(z-y)^\top H^{*}(z-y)+y^\top D^{*}y\bigr).\\
 &= \min_{y}\bigl( z^T L_G z +(z-y)^\top L_G(z-y)+ y^\top D^{*}y + t^{*} (z-y)^T\Pi(z-y)\bigr).
    \end{align*}
 Now, using the inequality  $2(a a^T + b b^T) \succeq (a-b)(a-b)^T$ with its trace variant gives
 \[
 z^\top (L_{G}+ W^{*})z \ge \min_{y}\bigl(\frac{1}{2} y^\top L_Gy+ y^\top D^{*}y + t^{*} (z-y)^T\Pi(z-y)\bigr)
 \]
 Next, applying another inequality that $2 \cdot \diag (L_{P}) \succeq L_{P}$ with its trace variant on graph  $P = F^{*}$ gives $2D^{*} \succeq L_{F^{*}}$, which inturn implies
 \[
    z^\top (L_{G}+ W^{*})z \ge \min_{y}\bigl(\frac{1}{2} y^\top (L_G + L_{F^{*}})y+ + t^{*} (z-y)^T\Pi(z-y)\bigr)
 \]
 Now, using the fact that $L_G + L_{F^{*}} \succeq t^{*} \cdot \Pi$ from the lemma statement gives:
  \[
    z^\top (L_{G}+ W^{*})z \ge \min_{y}\bigl(\frac{t^{*}}{2} y^\top \Pi y+ + t^{*} (z-y)^T\Pi(z-y)\bigr)
 \]
 Finally, rewriting
 \[ \frac{y^\top \Pi y}{2} +(z-y)^T\Pi(z-y) = \frac{3}{2}
  \left(y-\frac23z\right)^\top
  \Pi\left(y-\frac23z\right)
  +\frac{z^\top\Pi z}{3},
  \]
\begin{equation} \label{eq: opt_bound}
z^\top(L_G+W^*)z \ge \frac{t^*}{3}z^\top\Pi z \implies L_G+W^* \succeq\frac{t^*}{3}
\cdot \Pi.
\end{equation}
completes the proof.

Now, we observe that by choosing $W= W^{*}$, $t = t^{*}/3$, $H = H^{*}= L_G + 3(t^{*} /3)\Pi$ and from equations \ref{eq: weight_bound}, \ref{eq: rank_bound}, \ref{eq: opt_bound} , all constraints of the SDP in \ref{eq:constrained-sdp} are satisfied. Hence, by making this construction a feasible solution with objective value at least $\frac{t^{*}}{3}$.
\end{proof}

\subsection{Rounding algorithm} 
In this section, we finally present the bi-criteria approximation algorithm for the objective of improving algebraic connectivity as in ~\eqref{eq:discrete_obj}. 

We note that the bicriteria approximations we achieve for Algorihtm \ref{alg:sdp-rounding} are quite dependent on the $k,\theta$ values chosen in Steps 1 and 2 of the algorithm. If we reduce the edge budget (accordingly guarantees in Lemma \ref{lem:witness-proving} will change) and choose $\theta$ carefully, we get an $ O (1)$ approximation by adding exactly $ k$ edges. If we increase the edge budget and choose $\theta$ accordingly, then we can get a $(1+\epsilon)$ approximation.

\begin{algorithm}[H]
\caption{SDP-rounding algorithm}
\label{alg:sdp-rounding}
\begin{algorithmic}[1]
\Require Graph $G=(V,E)$ and positive integer budget $k$
\State Solve the SDP in ~\eqref{eq:constrained-sdp} with budget $k$ and obtain solution $(\hat t,\hat W =\sum_{e}\hat w_e b_e b_e^\top)$.
\State Set $\theta\gets\hat t/2$, $b\gets16k$, and $r\gets 17k$
\State Apply the rounding procedure of Lemma~\ref{lem:rounding} with $A=L_G$, $v_e=b_e$, $x_e=\hat w_e$, and parameters $\theta$, $b$, and $r$; let $F$ be the resulting multiset.
\State \Return $F$
\end{algorithmic}
\end{algorithm}

\begin{theorem}[Bicriteria guarantee for algebraic connectivity]
\label{thm:bicriteria-algebraic-connectivity}
If $F^*$ is an optimal
augmentation to problem~\eqref{eq:discrete_obj} with budget $k$ and $t^*=\lambda_2(L_G+L_{F^*})$, then
Algorithm~\ref{alg:sdp-rounding} returns a multiset $F$ of at most $17k$
unit edge copies such that
\[
\lambda_2\!\left(L_G+\sum_{e\in F}b_eb_e^\top\right)
\ge \frac{t^*}{6}.
\]
Repeated edges are counted with multiplicity; the output is drawn from
$\binom{V}{2}$ and need not consist of distinct missing edges.
\end{theorem}

\begin{proof}

We start the proof by looking at the fractional solution  $(\hat t,\hat W =\sum_{e}\hat w_e b_e b_e^\top)$ computed in Step~1 of 
Algorithm~\ref{alg:sdp-rounding} that satisfies the constraints in~\eqref{eq:constrained-sdp} given by
\[
 \sum_e\hat w_e\le k,\qquad
 L_G+\hat W\succeq\hat t I,\qquad H=L_G+3\hat t I,\qquad
 \Tr(H^{-1}\hat W)\le2k.
\]
Now, using \ref{lem:witness-proving}, we can say that the solution produced by the SDP should follow
\begin{equation}\label{eq:connection_ineq}
    \hat t\ge t^*/3.
\end{equation}
Given that we have a continuous weighted solution that gives a good approximation to the optimal value, the algorithm in steps~2 and~3 uses the rounding procedure developed in Lemma~\ref{lem:rounding} to convert them to unweighted edges. We now choose the parameters in Step~2 in a way that constraints $Z_0 \succ0$ and $\Tr(Z_0^{-1} \hat{W} \le b)$ in Lemma~\ref{lem:rounding} are satisfied with $b = ck$ (for small constant $c$). 

So, now by choosing $\theta=\hat t/2$, the initial matrix satisfies
\[
 Z_0=L_G+\hat W-\theta I
 \succeq\frac{\hat t}{2}I\succ0.
\]
Now, to bound the trace potential $\Tr(Z_0^{-1} \hat{W})$, we connect the matrices $Z_0,H$ and use the key trace constraint $\Tr(H^{-1}\hat W)\le2k$ present in (\ref{eq:constrained-sdp}) as follows:
\[
 Z_0-\frac18H
 =\frac78\bigl(L_G+\hat W-\hat t I\bigr)+\frac18\hat W
 \succeq0.
\]
Thus $Z_0^{-1}\preceq8H^{-1}$. Taking the trace against
$\hat W\succeq0$ and using the trace constraint $\Tr(H^{-1}\hat W)\le2k$ gives
\[
 \Tr(Z_0^{-1}\hat W)
 \le8\Tr(H^{-1}\hat W)
 \le16k=b.
\]

These inequalities verify the conditions of
Lemma~\ref{lem:rounding} for $A=L_G$, $v_e=b_e$, and
$x_e=\hat w_e$. Hence the rounding procedure in Step~3, with
$r=17k$, produces a multiset $F$ of at most $17k$ edges satisfying
\[
\begin{aligned}
 L_G+\sum_{e\in F}b_e b_e^\top
 &\succ\theta I+\left(\frac{r}{k+b}-1\right)\hat W=\frac{\hat t}{2}I
\end{aligned}
\]
This together with inequality \ref{eq:connection_ineq} implies that the multiset $F$ returned in Step~4 satisfies
\[
 \lambda_2\!\left(L_G+\sum_{e\in F}b_e b_e^\top\right)
 \ge\frac{\hat t}{2}\ge\frac{t^*}{6}.
\]
Together with $|F|\le r \le 17k$ completes the proof of the theorem.
\end{proof}

\subsection{Removing multiplicities}
In the case $n > 51k$, we show that the output multiset
returned by Algorithm~\ref{alg:sdp-rounding} can be converted into a set of distinct missing edges, with a factor of four loss in algebraic connectivity. As noted in the introduction, the case $n\le 51k$ will be handled independently, in Appendix~\ref{app:large-budget}

\begin{theorem}[Augmentation by distinct missing edges]
\label{thm:removing-multiplicities}
Let $G=(V,E)$ be a graph on $n>51k$ vertices, and let $F$ be
the multiset returned by Algorithm~\ref{alg:sdp-rounding}, with
$|F|\le17k$ and
\[
 \lambda_2(L_G+L_F)\ge\frac{t^*}{6}.
\]
Then there exists a set $Q\subseteq V^2\setminus E$
of at most $34k$ distinct edges such that
\[
 \lambda_2(L_G+L_{Q})
 \ge\frac14\lambda_2(L_G+L_F)
 \ge\frac{t^*}{24}.
\]
\end{theorem}

\begin{proof}
Let $m=|F| \le 17k$ and let $U$ be the set of endpoints of edges in $F$.
Since $|U|\le34k$ and $n>51k$, choose $m$ distinct auxiliary vertices outside $U$.
Replace each edge by a two-edge path through its auxiliary vertex.
Cauchy--Schwarz inequality bounds the resulting loss by a factor of two in approximation.
Removing length-two path edges that are already in $E$ also incurs at most a factor of two in approximation and leaves at most $2m\le34k$ distinct missing edges, yielding the claimed connectivity bound with total loss of 4 in approximation guarantees.
See Appendix~\ref{app:proof-removing-multiplicities} for the full proof.
\end{proof}

\section{Acknowledgements}
ChatGPT Astra and ChatGPT 6.1 (Sol) were used to discover many of the key results. We refer to the paragraph on \emph{Statement of AI Use} in Section~\ref{sec:intro} for details.

\bibliographystyle{acm}
\bibliography{ref}

\appendix
\section{Proofs of Technical Lemmas} 
\subsection{Proof of Lemma \ref{lem:standard-integrality-gap}}\label{app:integralit-gap}
\begin{proof}
First, let $F^*$ be an optimal set of at most $ck$ edges for the discrete problem. Each added edge contributes a rank-one matrix $b_e b_e^\top$ to the Laplacian, so $L_{F^*}$ has rank at most $ck$. Therefore, by the interlacing property of eigenvalues (e.g., see~\cite{horn2012matrix}),
\[
t_{\mathrm{disc}}^* = \lambda_2(L_G + L_{F^*}) \le \lambda_{ck+2}(L_G)
\]
For the path $P_n$, the eigenvalues satisfy
\[
\lambda_{ck+2}(L_G) = 2 - 2\cos\!\left(\frac{\pi(ck+1)}{n}\right) = 4\sin^2\!\left(\frac{\pi(ck+1)}{2n}\right).
\]
Applying the inequality $\sin(x) \le x$ gives
\begin{equation}\label{eq:discrete_gap}
     t_{\mathrm{disc}}^* \le 4\sin^2\!\left(\frac{\pi(ck+1)}{2n}\right) \le \frac{\pi^2(ck+1)^2}{n^2} \le \frac{4\pi^2c^2k^2}{n^2}.
\end{equation}

We next construct a feasible fractional augmentation for the SDP with total weight at most $k$. Choose an endpoint $v$ of the path, and let $F_w$ consist of all missing edges incident to $v$, each with weight $p=k/n$. There are $n-2$ such pairs, so their total weight is at most $(n-2)k/n \le k$, and each assigned weight is at most $1$. The existing path edge incident to $v$ has weight $1\ge p$. Thus, the fractionally augmented graph contains a spanning star centered at $v$, with each edge having weight at least $p$.

Let $L_{\mathrm{star}}$ denote the Laplacian of the unweighted star centered at $v$. Since the fractional augmentation assigns weight at least $p$ to each edge of this star, we have
\[
L_G + L_{F_w} \succeq pL_{\mathrm{star}}.
\]
Which in turn implies that
\[
\lambda_2(L_G + L_{F_w}) \ge p\lambda_2(L_{\mathrm{star}}).
\]
Since the algebraic connectivity of the unweighted star is $\lambda_2(L_{\mathrm{star}})=1$ and $p=k/n$, we obtain
\[
\lambda_2(L_G + L_{F_w}) \ge \frac{k}{n}.
\]
The weighted edge set $F_w$ constructed above is feasible for problem~\eqref{eq:standard-sdp}. Therefore, the optimality of $t_{\mathrm{conv}}^*$ gives
\[
t_{\mathrm{conv}}^* \ge \lambda_2(L_G + L_{F_w}) \ge \frac{k}{n}.
\]
Combining this lower bound with the upper bound on $t_{\mathrm{disc}}^*$ in equation~\eqref{eq:discrete_gap} yields
\[
t_{\mathrm{conv}}^* \ge \frac{n}{4c^2\pi^2k}\,t_{\mathrm{disc}}^*.
\]
This proves the claimed integrality gap.
\end{proof}

\subsection{Proof of Lemma \ref{thm:removing-multiplicities}}\label{app:proof-removing-multiplicities}
\begin{proof}
Let $m=|F|\le17k$ be the total count of edges in $F$, and let
$U\subseteq V$ be the set of their endpoints. Since every edge has 2 endpoints, we can say that
\[
|U|\le 2m \le34k.
\]
Now, using $n>51k$, there are at least $m$ vertices in $V\setminus U$. Let $z_1,\ldots,z_m\in V\setminus U$ be the some set of $m$ distinct vertices in set $V\setminus U$. We now replace $e_j = (u_j,v_j)$ in the set $F$ with two edges $(u_j,z_j),(z_j,v_j)$ into set $F_1$, Thus there will be total of $2m$ distinct edges in the set $P$. 

Now, using the Cauchy-Schwarz inequality on these edge Laplacians gives
\[
 (e_{u_j}-e_{v_j})^2
 \le2(e_{u_j}-e_{z_j})^2+2(e_{z_j}-e_{v_j})^2.
\]
Summing over all $(u_j,v_j) \in F$ gives
\[
L_G + 2L_p \succeq L_G+  L_F \succeq \frac{t^{*}}{6} \implies L_G + 2L_p \succeq L_G+  L_F \succeq \frac{t^{*}}{6}
\]
which in turn implies
\begin{equation} \label{eq: multiple}
    2(L_G+L_P) \succeq L_G + 2L_p \succeq\frac{t^{*}}{6}  \implies L_G+L_P\succeq \frac{t^{*}}{12}
\end{equation}
Now, though $P$ is not a multiset, it may have edges that overlap with already existing edges in $G =(V, E)$. Let $Q = P-E$ be the edges that do not overlap with edges in $E$. Then we can say that 
\[
2(L_G + L_Q) \succeq L_G +L_F
\]
due to the fact that the edges present in both $ G+Q$ and $ G+F$ are same and every edge in $2(L_G + L_Q)$ has weight of two, and  only some  edges in $L_G+L_F$ have weight of two. Now combining this with inequality \ref{eq: multiple} gives 
\[
2(L_G +L_Q) \succeq L_G+L_P \succeq\frac{t^{*}}{12} \implies L_G +L_Q  \succeq\frac{t^{*}}{24}
\]
Since $Q \subseteq P$ and $|P| = 2m \le 34k$, there is set of edges  $Q \subseteq V^2 \setminus E$ with $|Q| \le 34k$ which satisfies 
\[
L_G +L_Q  \succeq\frac{t^{*}}{24}
\]
completing the proof.
\end{proof}

\section{Algorithm for the case $k=\Omega(n)$}\label{app:large-budget}
In this section, we present an algorithm for the augmentation problem
\eqref{eq:discrete_obj} when $n\le51k$. In this regime, we use a diagonal
SDP derived from~\eqref{eq:standard-sdp} and round its solution to obtain a
simple graph.

\subsubsection*{Diagonal semidefinite program}
We consider the following diagonal SDP. The lemma below shows that it has a
feasible solution whose objective value is at least that of an optimal
solution to~\eqref{eq:discrete_obj}.
\begin{equation}\label{eq:diagonal-sdp}
\begin{aligned}
\text{maximize}\quad &t\\
\text{subject to}\quad
  &L_G+\diag(d)\succeq t\Pi,\\
  &\sum_{i\in V}d_i\le4k,\\
  &0\le d_i\le2(n-1),\qquad i\in V.
\end{aligned}
\end{equation}

\begin{lemma}[Feasible diagonal witness]\label{lem:diagonal-witness}
Let $F^*$ be an optimal augmentation for~\eqref{eq:discrete_obj}, and let
$t^*=\lambda_2(L_G+L_{F^*})$. Then the diagonal SDP~\eqref{eq:diagonal-sdp}
has a feasible solution with objective value at least $t^*$.
\end{lemma}

\begin{proof}
Define the vector $d^*$ by $d_i^*=2\deg_{F^*}(i)$ for every $i\in V$,
and let $D^*=\diag(d^*)$.

Then
\[
D^*-L_{F^*}=\sum_{(i,j)\in F^*}(e_i+e_j)(e_i+e_j)^\top.
\]
where $e_i$ is basis vector in $i$-th dimension.The matrix on the right-hand side is positive semidefinite, so
\[
D^*\succeq L_{F^*} \implies
L_G+D^*\succeq L_G+L_{F^*}\succeq t^*\Pi.
\]
Since $|F^*|\le k$, we also have
\[
\sum_{i\in V}d_i^*=2\sum_{i\in V}\deg_{F^*}(i)\le4k.
\]
Finally, since every vertex has degree at most $n-1$,
\[
D_{ii}^*=d_i^*=2\deg_{F^*}(i)\le2(n-1),\qquad i\in V.
\]
Thus, $d^*$ satisfies all the constraints of~\eqref{eq:diagonal-sdp} and
gives objective value $t^*$, as required.
\end{proof}

We next show how to round an integer diagonal vector to an edge set whose
Laplacian controls the corresponding projected diagonal matrix.

\begin{lemma}[Diagonal to Graph]\label{lem:balanced-arcs}
Let $V$ be a set of $n\ge2$ vertices, let $d_i\in\{0,\ldots,n-1\}$ be
integers, and let $D=\diag(d)$. Set $m=\sum_{i\in V}d_i$, and let
$r\in\{1,\ldots,n-1\}$ satisfy $m\le rn$. There is a polynomial-time
construction of an edge set $Z\subseteq\binom{V}{2}$ with $|Z|\le m+rn$
such that
\[
L_Z\succeq\frac14\Pi D\Pi,
\qquad
L_Z\succeq r\Pi.
\]
\end{lemma}

\begin{proof}
First, list the vertices cyclically and assign directed edges from each
source vertex $i$ to the next $d_i$ vertices in this order, continuing from
where the preceding source's assignment ended. Since $d_i\le n-1$, each
source is assigned distinct targets. Since the total number of assigned
edges is $m$, each target has indegree at most $\lceil m/n\rceil\le r$.
The resulting directed graph may contain self-loops, but it has no repeated
arcs. Let $\mathcal{A}$ denote its set of arcs.

We use this directed graph to bound the quadratic form of $D$:
\[
x^\top D x=\sum_{i\in V}d_i x_i^2.
\]
For a one-way arc $i\to j$ (that is, when $j\not\to i$), the
Cauchy--Schwarz inequality gives
\begin{equation}\label{eq:1}
    x_i^2\le2(x_i-x_j)^2+2x_j^2.
\end{equation}
If both $i\to j$ and $j\to i$ are present, we use
\begin{equation}\label{eq:2}
  x_i^2+x_j^2\le2(x_i^2+x_j^2).
\end{equation}
If there is a self-loop $i\to i$, then
\begin{equation}\label{eq:3}
 x_i^2\le2x_i^2.
\end{equation}
Summing these inequalities over all arcs yields
\[
x^\top D x\le
2\sum_{\substack{(i,j)\in\mathcal{A}\\(j,i)\notin\mathcal{A}}}(x_i-x_j)^2
+2\sum_{(i,j)\in\mathcal{A}}x_j^2.
\]
Since every vertex has indegree at most $r$, this implies
\[
x^\top D x\le
2\sum_{\substack{(i,j)\in\mathcal{A}\\(j,i)\notin\mathcal{A}}}(x_i-x_j)^2
+2r\sum_{j\in V}x_j^2.
\]
Let $F$ be the set of undirected edges for which exactly one of the two
possible directed arcs is present. Then $|F|\le\sum_i d_i=m$, and
\[
x^\top D x\le2x^\top L_Fx+2r\|x\|_2^2.
\]
Applying this inequality by replacing $x$ with $\Pi x$ and using $L_F\Pi=L_F$ gives
\begin{equation}\label{eq:clique}
    \Pi D\Pi\preceq2L_F+2r\Pi.
\end{equation}

We next represent $r\Pi$ by a graph Laplacian. Choose a set $U\subseteq V$
of $r$ vertices, and let $J$ be the set of all unordered pairs with at
least one endpoint in $U$. Let $P$ be the clique on $V\setminus U$. Then
\[
L_J=L_{K_n}-L_P.
\]
Since $L_{K_n}=n\Pi$ and
$L_P=(n-r)\Pi_{V\setminus U}$, where $\Pi_{V\setminus U}$ projects onto
the subspace of vectors supported on $V\setminus U$ and orthogonal to its
all-ones vector, we have $\Pi_{V\setminus U}\preceq\Pi$. Thus
\begin{equation}\label{eq:rpi}
    L_J=n\Pi-(n-r)\Pi_{V\setminus U}\succeq n\Pi-(n-r)\Pi\succeq r\Pi.
\end{equation}
Combining~\eqref{eq:clique} and~\eqref{eq:rpi} gives
\[
\Pi D\Pi\preceq2(L_F+L_J).
\]
Moreover, $|F|\le m$ and $|J|\le rn$. Set $Z=F\cup J$, so
$|Z|\le m+rn$. Since an edge can belong to both $F$ and $J$,
\[
L_F+L_J\preceq2L_Z.
\]
It follows that
\[
L_Z\succeq\frac12(L_F+L_J)\succeq\frac14\Pi D\Pi.
\]
Finally, $J\subseteq Z$, so~\eqref{eq:rpi} also gives
$L_Z\succeq L_J\succeq r\Pi$. This proves both claims.
\end{proof}

We now present an algorithm for solving~\eqref{eq:discrete_obj} when
$n\le51k$.

\begin{algorithm}[H]
\caption{Large-budget edge augmentation}
\label{alg:large-budget}
\begin{algorithmic}[1]
\Require Simple graph $G=(V,E)$ on $n\ge2$ vertices and integer budget $k\ge1$
with $n\le51k$
\State Compute an optimal solution $(\widehat t,\widehat d)$ to the SDP~\eqref{eq:diagonal-sdp}
\State $r\gets\lceil2k/n\rceil$
\If{$r\ge n-1$}
    \State \Return $\binom{V}{2}\setminus E$
\EndIf
\State $q_i\gets\lfloor\widehat d_i/2\rfloor$ for every $i\in V$
\State Apply Lemma~\ref{lem:balanced-arcs} with $d=q$ and $r$; let $Z$ be its output
\State \Return $Z\setminus E$
\end{algorithmic}
\end{algorithm}

The following theorem gives the running-time, edge-count, and algebraic-connectivity guarantees of Algorithm~\ref{alg:large-budget}.

\begin{theorem}[Large-budget augmentation]\label{thm:large-budget}
Let $G=(V,E)$ be a simple graph on $n\ge2$ vertices with $n\le51k$, and
let $t^*$ be the optimum value of~\eqref{eq:discrete_obj} with budget
$k\ge1$. Then
Algorithm~\ref{alg:large-budget} runs in polynomial time and returns a set
$S\subseteq\binom{V}{2}\setminus E$ with $|S|\le55k$ such that
\[
\lambda_2(L_G+L_S)\ge\frac{t^*}{11}.
\]
\end{theorem}

\begin{proof}
We start with the optimal SDP solution $(\widehat t,\widehat d)$ computed
in Step~1 of Algorithm~\ref{alg:large-budget}. By
Lemma~\ref{lem:diagonal-witness}, its objective value satisfies
$\widehat t\ge t^*$. Feasibility therefore gives
\[
L_G+\diag(\widehat d)\succeq\widehat t\Pi\succeq t^*\Pi.
\]
Since $\Pi L_G\Pi=L_G$, multiplying on the left and right by $\Pi$ yields
\begin{equation}\label{eq:fin_opt}
    L_G+\Pi\diag(\widehat d)\Pi\succeq t^*\Pi.
\end{equation}

Next, Step~2 of Algorithm~\ref{alg:large-budget} sets
$r=\lceil2k/n\rceil$, and Step~3 tests whether $r\ge n-1$. If this test
succeeds, Step~4 returns the complete graph. For $n=2$, this adds at most
one edge, which is at most $55k$. For $n\ge3$, the inequality
$r<(2k/n)+1$ and the condition $r\ge n-1$ imply
$2k>n(n-2)\ge\binom{n}{2}$. Thus, the number of missing edges is less
than $2k\le55k$. In either case, the edge bound holds. The complete graph
contains every feasible augmented graph, so monotonicity of algebraic
connectivity implies that its value is at least $t^*$. This proves both
claims in this branch.

Otherwise, the algorithm proceeds with Steps~5 and~6. In Step~5, it sets
$q_i=\lfloor\widehat d_i/2\rfloor$ and $m=\sum_{i\in V}q_i$. Since
$q_i\le\widehat d_i/2$ and the SDP constraint gives
$\sum_{i\in V}\widehat d_i\le4k$, we have
\[
m\le\frac12\sum_{i\in V}\widehat d_i\le2k\le rn,
\]
where the last inequality follows from $r\ge2k/n$. The bounds
$0\le\widehat d_i\le2(n-1)$ also imply
$q_i\in\{0,\ldots,n-1\}$. Hence the hypotheses of
Lemma~\ref{lem:balanced-arcs} hold. In Step~6, the algorithm applies this
lemma with $d=q$ and parameter $r$ to obtain an edge set $Z$ satisfying
$|Z|\le m+rn$. The augmentation returned in Step~7 is $S=Z\setminus E$. Therefore,
\[
|S|\le|Z|\le m+rn\le2k+rn<4k+n\le55k,
\]
where $r<(2k/n)+1$ gives the strict inequality and $n\le51k$ gives the
last one.

It remains to prove the spectral guarantee. Since $Z\subseteq E\cup S$,
Lemma~\ref{lem:balanced-arcs} implies
\[
\Pi\diag(q)\Pi\preceq 4L_Z \preceq 4L_{G\cup S},
\qquad
r\Pi\preceq  L_Z \preceq L_{G\cup S}.
\]
Moreover, $\widehat d_i<2q_i+2$ for every $i\in V$. Thus
\[
\Pi\diag(\widehat d)\Pi
\preceq2\Pi\diag(q)\Pi+2\Pi
\preceq\left(8+\frac2r\right)L_{G\cup S}.
\]
Since $L_G\preceq L_{G\cup S}$ and $r\ge1$, it follows that
\[
L_G+\Pi\diag(\widehat d)\Pi
\preceq\left(9+\frac2r\right)L_{G\cup S}
\preceq11L_{G\cup S}.
\]
Combining this with~\eqref{eq:fin_opt} gives
\[
L_{G\cup S}\succeq\frac{t^*}{11}\Pi,
\]
and hence $\lambda_2(L_{G\cup S})\ge t^*/11$, as required.

Finally, the SDP in Step~1 and the rounding in
Lemma~\ref{lem:balanced-arcs} can be computed in polynomial time. The
remaining operations are polynomial-time as well, so
Algorithm~\ref{alg:large-budget} runs in polynomial time.
\end{proof}

\end{document}